\documentclass[aps,pra,twocolumn,superscriptaddress,10pt,floatfix]{revtex4-2}

\usepackage{amsmath}
\usepackage{amssymb}
\usepackage{epsfig}
\usepackage{color}
\usepackage{adjustbox}
\usepackage{verbatim}
\usepackage[bookmarks]{hyperref}
\usepackage[normalem]{ulem}
\begin{document}

\title{Calculation of spectral properties of poly-Gaussian operators without diagonalization}

\author{G\'abor Homa}
\email{homa.gabor@wigner.hun-ren.hu}
\affiliation{HUN-REN Wigner Research Centre for Physics, P.~O.~Box 49, H-1525 Budapest, Hungary}

\author{Rich\'ard Balka}
\email{balkaricsi@gmail.com}
\affiliation{HUN-REN Alfr\'ed R\'enyi Institute of Mathematics, Re\'altanoda u.~13--15, H-1053 Budapest, Hungary}
\affiliation{Institute of Mathematics and Informatics, Eszterh\'azy K\'aroly Catholic University, Le\'anyka u.~4, H-3300 Eger, Hungary}

\author{Andr\'as Csord\'as}
\email{csordas@tristan.elte.hu}
\affiliation{Department of Physics of Complex Systems, E\"{o}tv\"{o}s Lor\'and University, ELTE, P\'azm\'any P\'eter s\'et\'any 1/A, H-1117 Budapest, Hungary}

\date{\today}

\begin{abstract}
We apply a moment-based method to approximate the spectra of poly-Gaussian operators, whose kernels are finite linear combinations of Gaussian kernels. For the polynomial Gaussian operators studied previously, diagonalization was also available. For poly-Gaussian operators, no comparable diagonalization is available in general, but their moments can be computed explicitly. We approximate the von Neumann entropy of a density operator and the Schatten--von Neumann 1-norm (trace norm) of a self-adjoint operator with negative eigenvalues. The method can be applied to the calculation of spectral characteristics of several other trace class operators, provided the characteristic is dominated by the largest eigenvalues.  
\end{abstract}

\maketitle

\section{Introduction}

Poly-Gaussian operators are integral operators whose kernels are finite linear combinations of Gaussian kernels. In continuous-variable quantum physics, they arise, for example, as finite mixtures of Gaussian states. The accurate calculation of quantum information quantities for non-Gaussian states, including states of this form, is a challenging problem \cite{PhysRevA.90.062329,Dias_2024,PhysRevResearch.6.033017,PhysRevA.106.052206,PhysRevA.87.062104,1rtk-1jsn,PhysRevA.97.062337,ramkumar2026,bu2026}.

A common approach to approximating the spectrum of such non-Gaussian operators is to truncate the infinite-dimensional Hilbert space and then diagonalize the resulting matrix numerically. In our previous work \cite{approx}states, we developed a method for approximating the eigenvalues of a self-adjoint trace-class operator from its moments. Under suitable conditions, the method provides rigorous bounds and super-exponential convergence for extremal eigenvalues \cite{approx}. For the polynomial Gaussian operators considered previously, diagonalization was also available. For the poly-Gaussian operators studied here, no comparable diagonalization is available in general, but the Gaussian form of the individual summands allows us to calculate the moments explicitly.

To illustrate what can be learned from the spectrum of a density operator $\hat{\rho}$, we recall several quantities of physical interest that are determined by its eigenvalues. The R\'enyi entropies give different weights to different parts of the spectrum \cite{Renyi1961}, while the Tsallis entropies arise in nonextensive statistical mechanics \cite{Tsallis1988}. At orders zero and infinity, the R\'enyi entropies depend only on the rank of the state and its largest eigenvalue, respectively \cite{Renner2005,Koenig2009}. The purity $\operatorname{Tr}(\hat{\rho}^2)$ and the linear entropy $1-\operatorname{Tr}(\hat{\rho}^2)$ are simple measures of mixedness \cite{NielsenChuang2010}.

The spectrum also tells us how many eigenstates are populated. The rank of a density operator counts its nonzero eigenvalues, while the effective dimension $1/\operatorname{Tr}(\hat{\rho}^2)$ estimates the number of significantly populated eigenstates \cite{NielsenChuang2010,Linden2009}. More generally, for a self-adjoint operator, the Schatten $p$-norm is the $\ell_p$-norm of its eigenvalues \cite{Schatten1960,Watrous2018}. For two commuting density operators, the eigenvalues paired in a common eigenbasis determine the quantum relative entropy \cite{Umegaki1962,Vedral2002}, the fidelity \cite{Uhlmann1976,Jozsa1994}, and the trace distance \cite{Helstrom1976,NielsenChuang2010}.

For a pure bipartite state, the spectrum of either reduced density operator carries information about entanglement. Its rank gives the Schmidt rank, and its von Neumann entropy gives the entanglement entropy \cite{Bennett1996,Horodecki2009}. The full entanglement spectrum can also reveal features of topological phases of matter \cite{LiHaldane2008}. In many-body systems, the closing of the energy gap of the Hamiltonian can signal a quantum phase transition \cite{Sachdev2011}. For a Gibbs state at known temperature, ratios of the eigenvalues of the density operator determine energy differences of the Hamiltonian \cite{LandauLifshitz1980}.

Our two examples illustrate how positivity enters the calculation of spectral quantities from moments \cite{approx,Newton}. For a density operator, the distribution of its eigenvalues determines the von Neumann entropy \cite{Neumann,Neumann1927,Delgado,Shirokov2010,ohya2004quantum,Kotaro,Catana}, while its Schatten--von Neumann 1-norm is always one. For a self-adjoint operator of unit trace with negative eigenvalues, the Schatten--von Neumann 1-norm \cite{schatten1946cross1,schatten1946cross2,schatten1948cross3} exceeds one by twice the sum of the absolute values of its negative eigenvalues.

\section{Von Neumann entropy and Schatten--von Neumann 1-norm of poly-Gaussian operators}
\label{subsec: Poly-Gauss}

Let $\hat{O}$ be a self-adjoint trace-class operator with eigenvalues $\lambda_k$, counted with multiplicity. For $n\geq 1$, its $n$th moment is
\[
M_n=\text{Tr}\, \hat{O}^n= \sum_{k=1}^\infty \lambda_k^n.
\]
The positivity of $\hat O$ can be characterized in terms of the elementary symmetric functions $e_n$ of its eigenvalues \cite{Newton}. These are defined by
\[
e_n=\sum_{1\leq i_1< \ldots <i_n} \lambda_{i_1}\lambda_{i_2} \ldots\lambda_{i_n} \quad \text{for} \quad n \geq 1.
\]
For a density operator $\hat{\rho}$, $2e_2=1-\operatorname{Tr}(\hat{\rho}^2)$ is the linear entropy \cite{Neumann,Neumann1927,Newton,BLH}.
The coefficients $e_n$ can be computed from the moments using the determinant formula
\begin{equation}
e_n=\frac{1}{n!} \left| \begin{array}{ccccc}
M_1 & 1 & 0 & 0 & \ldots \\
M_2 & M_1 & 2 & 0 & \ldots \\
\vdots & \vdots & \ddots & \ddots & \vdots \\
M_{n-1} & M_{n-2} & \ldots & M_1 & n-1 \\
M_n & M_{n-1} & \ldots & M_2 & M_1
\end{array}\right|.
\label{eq:from_moments_to_ek1}
\end{equation}
Alternatively, they can be computed recursively:
\begin{equation}
e_0=1, \qquad e_n=\frac1n \sum_{j=1}^n (-1)^{j-1} M_j e_{n-j} \quad (n \geq 1). 
\label{eq:from_moments_to_ek2}
\end{equation}
The operator $\hat O$ is positive semidefinite if and only if $e_n\geq 0$ for every $n\geq 1$ \cite{Simon,Newton}.

The coefficients $e_n$ appear in the expansion 
\[
\prod_{k=1}^\infty (1+\lambda_k x) =\sum_{n=0}^\infty e_n x^n,
\]
which is finite for all $x$ by \cite{Simon}, see also \cite{Newton}.
Each nonzero eigenvalue $\lambda_k$ gives a zero $x_k=-1/\lambda_k$ of the product on the left-hand side. To approximate the eigenvalues, we truncate the series on the right-hand side at order $N$ and take the negative reciprocals of the real roots of the resulting polynomial. Writing $p_N(x)=\sum_{n=0}^{N}e_n x^n$, we obtain the approximations
\[
\Lambda_N=\left\{-1/x : x\in\mathbb R,\ p_N(x)=0\right\}.
\]
We denote by $\lambda_i^{(N)}$ the elements of $\Lambda_N$, and  
the roots are counted with multiplicity when forming sums. Spectral quantities dominated by the eigenvalues of largest modulus can thus be estimated from the first $N$ moments without diagonalizing $\hat O$.

%\begin{widetext}
\begin{figure*}[t]
\centering
\includegraphics[width=0.48\linewidth]{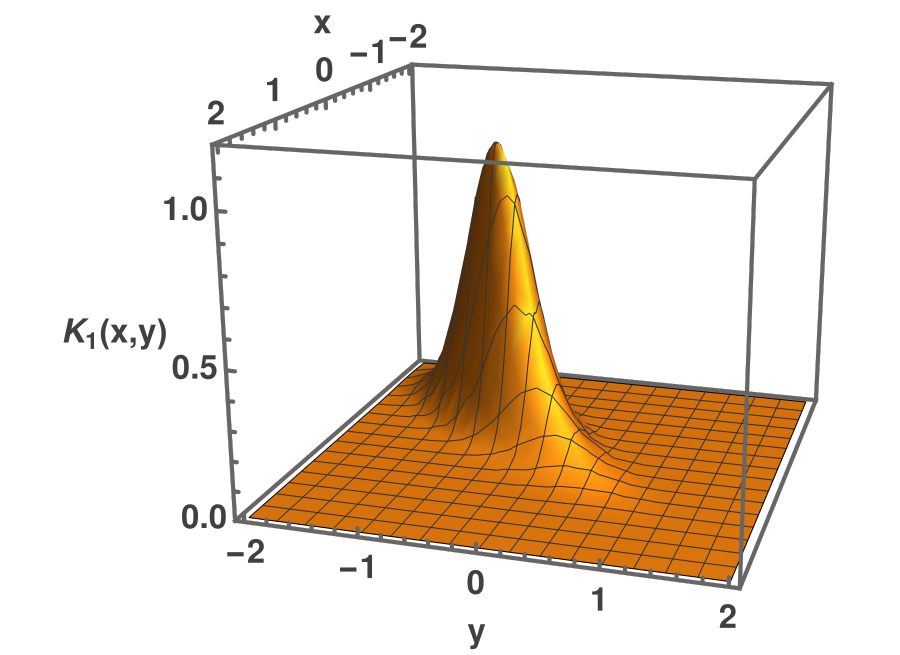}%
\hfill\includegraphics[width=0.48\linewidth]{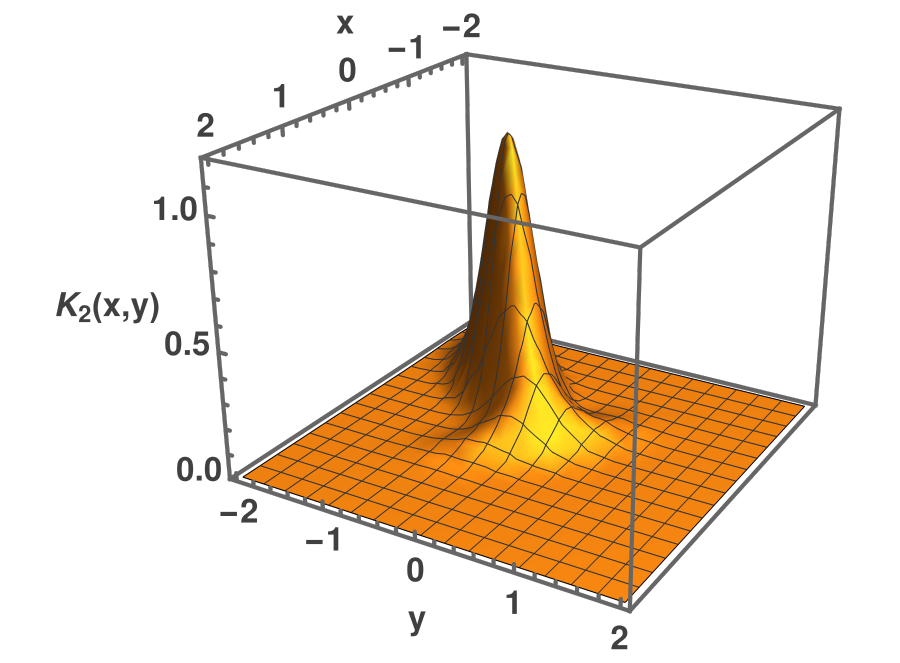}
\caption{Poly-Gaussian kernels in the two examples. In the left panel, both Gaussian terms represent positive operators. In the right panel, one of the two operators has negative eigenvalues. The parameters are given in the text.}
\label{fig:gaussians}
\end{figure*}
%\end{widetext}

For our numerical examples, consider a self-adjoint integral operator $\hat K$ with kernel $K(x,y)$, acting as
\[
(\hat{K}f)(x) = \int_{-\infty}^\infty K(x,y)f(y)\,\mathrm{d}y.
\]
We define the poly-Gaussian operator $\hat K_{\text{POG}}$ by its position-space kernel
\begin{equation*}
K_\text{POG}(x,y):=\frac{1}{N_K} \sum_{j=1}^{m} \alpha_j K_{G_{j}}(x,y),
\end{equation*}
where each $K_{G_j}$ is the kernel of a self-adjoint Gaussian operator and the coefficients $\alpha_j$ are real.
%for all $j\in\mathbb{N}$, $\sum_{j=1}^m \alpha_j=1$, 
In both examples we choose $N_K$ so that $\int_{\mathbb R}K_{\text{POG}}(x,x)\,\mathrm{d}x=1$. The eigenvalues of the individual Gaussian operators are known, but there is no general formula for the eigenvalues of their sum when the operators do not commute.
The individual kernels have the form
\begin{eqnarray}
&&K_{G_{j}}(x,y)=\exp \Bigl[-A_j (x-y)^2 -iB_j (x^2-y^2)\Bigr. 
\nonumber \\
&&\Bigl. -C_j(x+y)^2-iD_j(x-y)-E_j(x+y)+F_j\Bigr], \nonumber
\end{eqnarray} 
the parameters  $A_j,B_j,C_j,D_j,E_j,F_j$ are real numbers. The Gaussian operator with kernel $K_{G_j}$ is positive semidefinite if $A_j\geq C_j>0$ \cite{Bernád2018,HBCSCS,HCSB,balka2024positivity}. For the generalization to $d>1$, where $\mathbf{x},\mathbf{y}\in\mathbb R^d$, see Refs.~\cite{approx,balka2024positivity}.

In the position representation, the $n$th moment of $\hat K$ is
\begin{eqnarray}
M_n&=& \int_{-\infty}^\infty \ldots \int_{-\infty}^\infty  K(x_1,x_2)K(x_2,x_3) \ldots \nonumber \\
&&\ldots K(x_{n-1},x_n) K(x_n,x_1) \, \mathrm{d}x_1\ldots \mathrm{d} x_n. \nonumber
\end{eqnarray}

In the first example, shown in the left panel of Fig.~\ref{fig:gaussians}, we take $m=2$, $d=1$, and $\alpha_1=\alpha_2=1$. The parameters $(A_j,B_j,C_j,D_j,E_j,F_j)$ are $(5,0,1,0,3,0)$ and $(6,0,1,0,0,0)$ for $j=1$ and $2$, respectively. Both Gaussian operators are positive semidefinite, so their normalized sum $\hat{\rho}=\hat K_{\text{POG}}$ is a density operator.

%We now test our estimate for an integral operator whose kernel is a convex combination of the kernels of two different positive semidefinite Gaussian integral operators with unit trace.

\begin{figure}[tbp]
\centering
\includegraphics[angle=270,width=\linewidth]
  {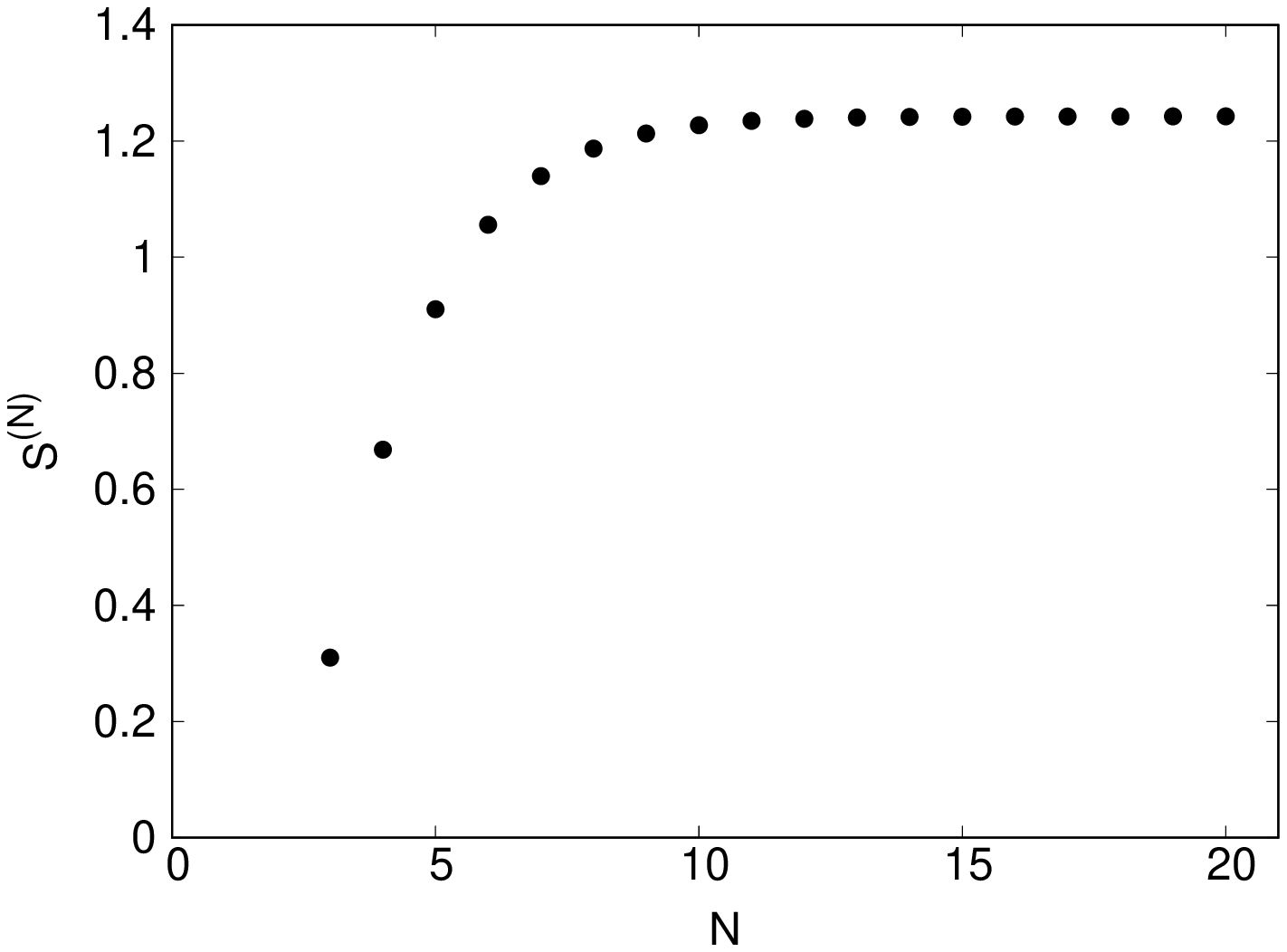}
\caption{Approximate von Neumann entropy $S^{(N)}$ as a function of $N$. The data include the values in Table~\ref{t:tab_Neumann_entropy} and extend to higher truncation orders.}
  \label{fig:Neumann_entropy}
\end{figure}

Table~\ref{t:tab_Neumann_entropy} shows how the approximate eigenvalues $\lambda_i^{(N)}$ in the upper panel can be used to estimate the von Neumann entropy:
%$S= - \sum^{\infty}_{i=0}\lambda_i \log{\lambda_i} $ by $S^{(N)}= - \sum_{i=0}\lambda^{(N)}_i \log{\lambda^{(N)}_i}$.
\[
S=-\sum_{i=1}^{\infty}\lambda_i\log\lambda_i
\quad\approx\quad S^{(N)}=-\sum_i\lambda_i^{(N)}\log\lambda_i^{(N)}.
\]
%, where $\lambda^{(N)}_i$ denotes the $N$-th approximation of the $i$th eigenvalue. 
We set the Boltzmann constant $k_B=1$. Figure~\ref{fig:Neumann_entropy} shows how rapidly the estimate stabilizes as $N$ increases.

\begin{table}[!htbp]
\centering\footnotesize
\setlength{\arraycolsep}{2pt}
\(
\begin{array}{|c||c|c|c|c|c|c|c|}
	\hline
	N & \lambda_1 & \lambda_2 & \lambda_3 & \lambda_4 & \lambda_5 & \lambda_6 & \lambda_7 \\ \hline
	3 & 0.5924 & & & & & & \\
	4 & 0.5703 & 0.2538  & & & & & \\
	5 & 0.5714 & 0.2300 & 0.1182 & & & & \\
	6 & 0.5713 & 0.2317 & 0.1001 & 0.0588 & & & \\
	7 & 0.5713 & 0.2316 & 0.1017 & 0.0480 & 0.0291 & & \\
	8 & 0.5713 & 0.2316 & 0.1017 & 0.0490 & 0.0237 & 0.0140 & \\
	9 & 0.5713 & 0.2316 & 0.1017 & 0.0490 & 0.0241 & 0.0115 & 0.0066 \\
	\hline
\end{array}
\)\par\smallskip
\(
\begin{array}{|c||c|c|c|c|c|c|}
	\hline
	N & 3 & 4 & 5 & 6 & 7 & 8 \\
	\hline
	S^{(N)} & 0.31016 & 0.66832 & 0.91027 & 1.05567& 1.1397& 1.18704 \\
%	& 0.592412 & 0.824082 & 0.919608 & 0.961946 & 0.981786 & 0.991294 \\
	\hline\hline
	N & 9 & 10 & 11 & 12 & 13 & 14 \\
	\hline
	S^{(N)} & 1.21309 & 1.22714 & 1.23456 & 1.23842 & 1.24039 & 1.24139 \\
        \hline
        %	 & 0.995864 & 0.998049 & 0.999086 & 0.999575 & 0.999803 & 0.999909 \\
	%	0.999959
      \end{array}
      \)\par
\caption{Approximate eigenvalues (upper panel) and von Neumann entropy (lower panel) of the density operator in the first example, at truncation order $N$. The calculations used up to 50 digits of working precision.}
\label{t:tab_Neumann_entropy}
\end{table}

In the second example, shown in the right panel of Fig.~\ref{fig:gaussians}, the two Gaussian operators again have positive weights, but the second operator has negative eigenvalues. We use the same parameters as in the first example except that $A_2=1$ and $C_2=6$. The upper panel of Table~\ref{t:tab_Schatten_norm} shows a negative approximate eigenvalue for $N\geq 7$ among the orders displayed. Since the operator is not positive semidefinite, its von Neumann entropy is undefined. We therefore calculate its Schatten--von Neumann 1-norm $T_1$,
%Tables \ref{t:tab_Neumann_entropy} and \ref{t:tab_Schatten_norm} clearly illustrate the fast convergence of the von Neumann entropy and Schatten--von Neumann norm
\[
T_1:=\|\hat K\|_1=\sum_{i=1}^\infty |\lambda_i| \quad\approx\quad T^{(N)}_1:=\sum_i |\lambda_i^{(N)}|.
\]
For a self-adjoint operator of unit trace, the Schatten--von Neumann 1-norm exceeds one whenever the operator has a negative eigenvalue. The lower panel of Table~\ref{t:tab_Schatten_norm} shows that the estimate $T^{(N)}_1$ stabilizes near $1.00661$.

\begin{table}[!htbp]
\centering\footnotesize
\setlength{\arraycolsep}{2pt}
\(
\begin{array}{|c||c|c|c|c|c|c|c|}
	\hline
	N & \lambda_1 & \lambda_2 & \lambda_3 & \lambda_4 & \lambda_5 & \lambda_6 & \lambda_7 \\ \hline
	3 & 0.6054 & & & & & & \\	
	4 & 0.5946 & 0.2432 & & & & & \\
	5 & 0.5948 & 0.2379 & 0.1072 & 0.0421 & 0.0180 & & \\	
	6 & 0.5948 & 0.2380 & 0.1069 & 0.0435 & 0.0160 & 0.0010 & \\
	7 & 0.5948 & 0.2380 & 0.1069 & 0.0438 & 0.0141 & 0.0050 & -0.0026 \\
	8 & 0.5948 & 0.2380 & 0.1069 & 0.0438 & 0.0143 & 0.0041 & -0.0030 \\
	9 & 0.5948 & 0.2380 & 0.1069 & 0.0438 & 0.0143 & 0.0041 & -0.0030 \\	
	\hline
\end{array}
\)\par\smallskip
\(
\begin{array}{|c||c|c|c|c|c|c|}
	\hline
	N & 3 & 4 & 5 & 6 & 7 & 8 \\
	\hline
	T^{(N)}_1 & 0.60543 & 0.83779 & 1. & 1. & 1.00513 & 1.00608 \\
%	0.605432 & 0.837792 & 1. & 1. & 1. & 1. \\
	\hline\hline
	N & 9 & 10 & 11 & 12 & 13 & 14 \\
	\hline
	T^{(N)}_1 & 1.00651 &	1.00656 & 1.00658 & 1.00661 & 1.00661 & 1.00661 \\ 
%	&  1. & 1. & 1. & 1. & 1. & 1.\\
	\hline
\end{array}
\)\par
\caption{Approximate eigenvalues (upper panel) and Schatten--von Neumann 1-norm (lower panel) of the operator in the second example, at truncation order $N$. The calculations used up to 50 digits of working precision.}
\label{t:tab_Schatten_norm}
\end{table}

%\begin{figure}
%\includegraphics[width=0.8\linewidth]{entropy.pdf}
%\end{figure}

%\begin{table} 
%{\color{red}
%\begin{center}
%\begin{tabular}{ |c|c|c|}
%\hline 
% $k$   & $\lambda_{k}$ & $S^{(k)}_{vN}$\\
%\hline
%$0$ &  $0.571344$ & $0.310159$ \\
%\hline
%$1$  &   $0.231643$ & $0.66832$  \\
%\hline
%$2$  & $0.101693$ &  $0.910267$  \\
%\hline
%$3$ & $ 0.0489803 $ & $1.05567$  \\
%\hline
%$4$ & $0.0240985$ & $1.1397$  \\
%\hline
%$5$ &  $0.0116679$ & $1.18704$  \\
%\hline
%$6$ & $0.00559115$ &$1.21309$ \\
%\hline
%$7$ & $0.00265188$  & $1.22714$ \\
%\hline
%$8$ & $0.00124747$ & $1.23456$ \\
%\hline
%$9$ & $0.000582594$ & $1.23842$   \\
%\hlinebasis
%$10$ & $0.00027041$ & $1.24039$  \\
%\hline
%$11$ &  $ 0.000124832$ & $1.24139$  \\
%\hline
%$12$ & $0.0000573632$ &$1.24189$ \\
%\hline
%$13$ & $0.0000260296$ &$1.24213$ \\
%\hline
%$14$ & $0.0000134644$ &$1.24226$ \\
%\hline
%\end{tabular} 
%\end{center}
%\caption{The first column $\lambda_k$ contains the first $15$ eigenvalues ordered from the largest to the smallest absolute value. The column $S^{(k)}_{vN}$   contains the estimated von Neumann-entropy $- \sum_{i=0}\lambda^{(k)}_i \log{\lambda^{(k)}_i}$  in the units $k_B=1$.}
%\label{t:tab_polynomial_gauss}

%\end{table}

 \section{Concluding Remarks}

For poly-Gaussian operators, computing the matrix elements in a chosen basis may require numerical integration. The moment method approximates spectral quantities directly from a finite number of moments. Our numerical results suggest super-exponential convergence for individual eigenvalues. Such convergence has been proved for extremal eigenvalues under the conditions given in Ref.~\cite{approx}. We conjecture that the same rate holds for each nonzero eigenvalue.

The main numerical difficulty is computing $e_n$ accurately from the moments $M_k$. As $n$ increases, the matrix in Eq.~\eqref{eq:from_moments_to_ek1} becomes increasingly ill-conditioned, and the alternating signs in the recursion \eqref{eq:from_moments_to_ek2} can lead to cancellation. Both approaches can require high working precision, sometimes around 60 digits even for moderate $n$. In our examples, the moments $M_n$ typically decay much more slowly than the coefficients $e_n$. Estimates of the absolute errors are given in Ref.~\cite{approx}.

%We apply this framework to accurately estimate the von Neumann entropy and the trace norm in non-Gaussian cases. Finally, we demonstrate the efficiency of the method through numerical examples of both positive semidefinite and non-positive poly-Gaussian integral operators.  

The method can be applied to a broad class of other problems as well, especially to higher-dimensional open quantum systems when the required moments can be computed and the spectral quantity of interest is dominated by the eigenvalues of largest modulus.

\begin{acknowledgments}
We are grateful to Andr\'as Bodor, Andr\'as Frigyik, M\'aty\'as Koniorczyk, Mikl\'os Pint\'er, and G\'eza T\'oth for helpful discussions. We used ChatGPT (OpenAI) to edit the English, double-check mathematical expressions and notation, and refine the \LaTeX{} layout.
%A. Cs. was supported by the Hungarian National Research, Development and Innovation Office within the Quantum Information National Laboratory of Hungary grants no.~2022-2.1.1-NL-2022-00004 and 134437.

G\'abor Homa acknowledges support from the 2021 Thematic Excellence Programme of the NKFIH (Project No.~TKP2021-NVA-04). 

Rich\'ard Balka was supported by the National Research, Development and Innovation Office -- NKFIH, grant no.~146922, and by the J\'anos Bolyai Research Scholarship of the Hungarian Academy of Sciences.

\end{acknowledgments}

%\subsection*{Declaration and conflict of interest} We confirm that the manuscript has not published elsewhere and is not under consideration by another journal. The authors have no conflict of interest to declare. 
\bibliography{entanglement.bib}

\end{document}